\documentclass[11pt,a4paper]{article}

\usepackage[T1]{fontenc}
\usepackage[utf8]{inputenc} % Remove if using LuaLaTeX or XeLaTeX
\usepackage{graphicx}
\usepackage{amsmath,amssymb}
\usepackage{cite}
\usepackage[colorlinks=true,linkcolor=blue,citecolor=blue,urlcolor=blue]{hyperref}
\usepackage{QCDEX2026}

\begin{document}

% Small workshop logo in the upper-left corner of the first page.
\noindent\includegraphics[width=0.4\textwidth]{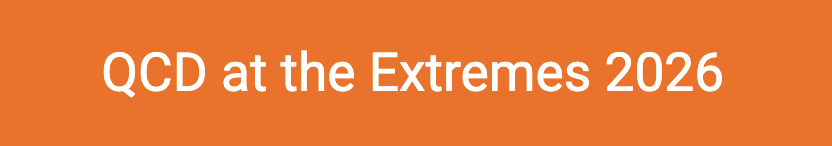}\par
\vspace{0.6em}
\begin{center}
  {\LARGE\bfseries 
 Perturbative matching and 
 the low transverse momentum region in 
 vector boson 
 production\par}  
  \vspace{0.8em}
  {\large
    L.~Favart$^{1}$, F.~Hautmann$^{2}$, A.~Lelek$^{3}$ 
    and L.~Moureaux$^{4}$\par}  
  \vspace{0.5em}
  {\small
    $^{1}$Universit{\' e} Libre de Bruxelles, Brussels, Belgium\par
    $^{2}$University of Oxford, Oxford, United Kingdom\par
    $^{3}$Universiteit Antwerpen, Antwerpen, Belgium\par
    $^{4}$Universit{\" a}t Hamburg, Hamburg, Germany\par}
  \vspace{0.35em}
 % {\small $^{*}$Corresponding author: \href{mailto:aleksandra.lelek@uantwerpen.be}{aleksandra.lelek@uantwerpen.be}\par}
  \vspace{0.35em}
%  {\small\itshape refereed by the conveners of QCDEX2026\par}
\end{center}
\vspace{0.5em}

\begin{abstract}
Vector boson production cross sections 
at low transverse momenta $p_T$ 
obey transverse-momentum dependent (TMD) 
factorization, and are used to make determinations of 
TMD parton distributions. These determinations 
are affected by power corrections to the low-$p_T$ 
factorization. Perturbative matching methods 
allow one to take power corrections into account. 
We discuss aspects of the matching, using the parton branching 
formulation of TMD evolution, and present a study of 
its influence on TMD extractions. 
\end{abstract}


\section{Introduction}

Experimental measurements of the  transverse momentum  $p_T$ of 
vector bosons produced in hadronic collisions,  
 in the region $p_T \ll M$ 
where 
$M$ is the vector boson's invariant mass,   
are sensitive to 
the 
QCD 
transverse-momentum dependent (TMD) 
 factorization in the Sudakov 
region~\cite{Collins:2011zzd,Aybat:2011zv,Collins:1984kg}, and  
 have been used to make determinations of 
 non-perturbative TMD parton 
 distributions~\cite{Angeles-Martinez:2015sea,Abdulov:2021ivr} 
 and rapidity-evolution, or 
 Collins-Soper~\cite{Collins:1981va,Collins:1981uk}, kernel. 

However, the extractions of these non-perturbative components 
of the $p_T$ differential cross section are also affected by the 
treatment of the power corrections to the 
low-$p_T$ factorization~\cite{Balitsky:2017gis,Balitsky:2024ozy,Vladimirov:2023aot,Inglis-Whalen:2021bea}. 
These corrections involve, besides 
terms suppressed by powers $(\Lambda_{\rm{QCD}} / M)^n$ corresponding to 
higher-twist correlation functions, contributions 
 proportional to  powers $(p_T / M)^n$ from the hard scattering as well as 
  contributions in powers $(k_T / M)^n$ from TMD distributions, where 
 $k_T$ is the transverse momentum of the parton whose TMD 
 distribution is measured. 

Different extractions of non-perturbative TMD quantities in the literature 
treat power corrections differently.  For instance, 
Refs.~\cite{JAMCollaborationTMDAnalysisGroup:2025mss,Moos:2025sal,Bacchetta:2025ara,Bacchetta:2024qre}, employing 
the approach~\cite{Collins:2011zzd,Aybat:2011zv},   
extract TMD parton distributions 
using the low-$p_T$ factorization at leading power 
and do not  include  power corrections of any kind;  
Refs.~\cite{Camarda:2025lbt,Camarda:2022qdg,Billis:2024dqq,Isaacson:2022rts}, 
based on~\cite{Collins:1984kg}, make a determination of 
non-perturbative contributions at low $p_T$ and include 
hard-scattering power corrections in $(p_T / M)^n$ through a 
 matching of resummation with finite-order perturbation theory (i.e., by 
 adding the $W$- and $Y$-terms, in the terminology~\cite{Collins:1984kg}, 
 and a suitable counterterm),   while they do not attempt to 
 extract TMD parton distributions, or associated power corrections.   
 
 In this article we consider the framework 
of Refs.~\cite{Bubanja:2023nrd,Zhan:2024lym,Favart:2026vcn,Favart:2026wfc}. 
These employ the 
 parton branching (PB) formulation~\cite{Hautmann:2017xtx,Hautmann:2017fcj,BermudezMartinez:2018fsv} of TMD evolution, and 
 extract TMD parton distributions by including 
 power corrections   from  hard scattering and TMD evolution  
 through  a perturbative matching of the form 
 proposed in Ref.~\cite{Collins:2000gd},  which is different from 
  the additive matching of $W$- and $Y$-terms, and closer to the 
  parton-shower matching~\cite{Alwall:2014hca}.  
   We discuss the impact  of power corrections 
   by examining the 
role of this  matching in the 
determination of non-perturbative TMD parameters from 
fits to $Z$-boson measurements at the LHC. 

  In the following, we first describe the set-up for the analysis of the 
 $Z$-boson $p_T$  differential cross section; next we 
 illustrate the influence of the 
 matching  on the non-perturbative TMD extraction.

\section{Z-boson transverse momentum distribution}

Theoretical predictions for the 
$Z$-boson transverse momentum distribution 
 are obtained from the PB TMD approach 
according to the method set up in 
Refs.~\cite{BermudezMartinez:2019anj,BermudezMartinez:2020tys}. 
This is based on the matching procedure, 
designed to  combine consistently, without 
double counting,  
next-to-leading-order  (NLO) hard-scattering 
matrix elements (from 
the  
{\scshape MadGraph5\_aMC@NLO}, or 
 MCatNLO for short, event generator~\cite{Alwall:2014hca}) with 
the parton branching (PB) evolution of TMD 
distributions~\cite{Hautmann:2017xtx,Hautmann:2017fcj} 
at next-to-leading-logarithmic (NLL) accuracy 
(implemented in the 
{\sc Cascade}  Monte Carlo event 
 generator~\cite{CASCADE:2021bxe,CASCADE:2010clj}).  
 As discussed 
 in~\cite{BermudezMartinez:2019anj,Abdulhamid:2021xtt,Yang:2022qgk}, 
this procedure uses the 
 {\sc Herwig}6~\cite{Corcella:2002jc,Corcella:2000bw} subtraction
 terms in MCatNLO, 
as these are based on the same conditions 
for angular 
ordering~\cite{Marchesini:1987cf,Catani:1990rr,Hautmann:2019biw,Hautmann:2025fkw} 
 as the PB TMD distributions, while  
final state parton showers
are generated from  {\sc Pythia}6~\cite{Sjostrand:2006za}, including
photon radiation. The predictions thus obtained depend on the 
non-perturbative parameters of the 
TMD distribution~\cite{BermudezMartinez:2018fsv}. 
In the simplest parameterization, this comes down 
to the Gaussian width, $q_s$, at the 
initial evolution scale $\mu_0 \sim {\cal O} (1$ GeV). 
The non-perturbative parameter 
$q_s$ can be determined from fits of the 
predictions to experimental 
data for the $Z$-boson 
$p_T$~\cite{Bubanja:2023nrd,Favart:2026vcn}.

The  NLO-matched TMD calculation is 
characterized by  two momentum scales: 
the scale $\mu_m$, separating parton emissions which belong to the 
hard matrix elements and parton emissions which belong to the 
PB TMD evolution so as to avoid double counting; and 
the scale $\mu_k$,  
 representing the minimum transverse momentum involved in the hard 
 process, and providing an upper bound on the partonic transverse 
 momentum $k_T$ in the evolved TMD distribution. 
 The scale $\mu_m$ controls the momentum above which the phase space 
 is populated by  hard scattering events,  
   associated with power corrections in 
   $p_T / M$~\cite{BermudezMartinez:2019anj,BermudezMartinez:2020tys};  
 the scale $\mu_k$, on the other hand,  
 is associated with  corrections in $k_T$ from 
 the transverse momentum broadening 
 in the TMD 
 evolution~\cite{BermudezMartinez:2021lxz,BermudezMartinez:2022bpj}.

  The matching scales $\mu_m$ and $\mu_k$ are on the order of 
the  hard scales in the process, but their precise value   
  is arbitrary, and can be varied. 
  In most applications, 
  the matching scale $\mu_m$ is 
set within the MCatNLO Monte Carlo generator 
and the scale $\mu_k$ is set to be equal to $\mu_m$: 
$ r \equiv \mu_k / \mu_m = 1$. 
 Different 
choices for the scaling parameter 
$r$, however, are possible in 
the  {\sc Cascade}  Monte Carlo,  
influencing the shape 
of the $p_T$ distribution.

\begin{figure}
    \centering
    \includegraphics[width=0.55\linewidth]{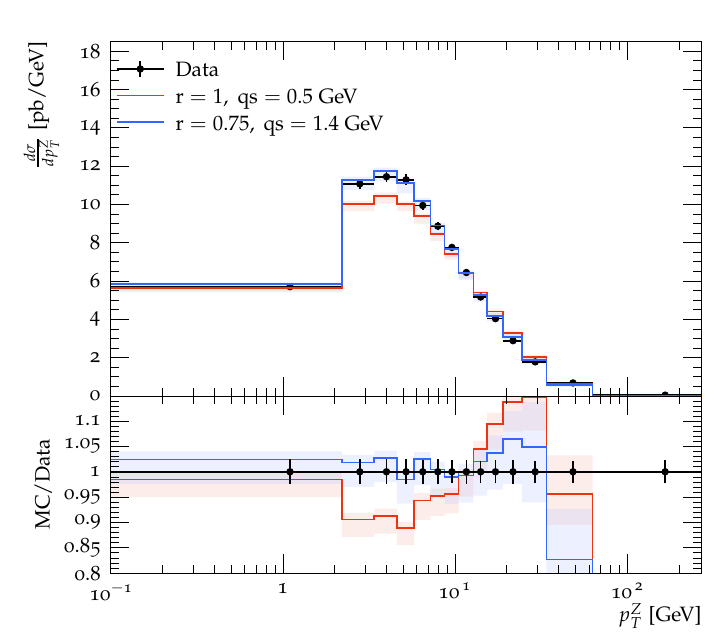}
    \caption{PB TMD predictions for 
    the $Z$-boson transverse momentum distribution at $\sqrt{s} = $ 13 TeV, 
     for different 
    values of the matching scale ratio $r$ and 
    TMD Gaussian width $q_s$~\protect\cite{Favart:2026vcn}, 
    compared with LHCb measurements~\protect\cite{LHCb:2021huf}.
    }
    \label{fig:mat-fig1}
\end{figure}

In  Fig.~\ref{fig:mat-fig1} 
we consider  $Z$-boson 
production at $\sqrt{s} = $ 13 TeV  
in the LHCb kinematics~\cite{LHCb:2021huf},   
 in the region of invariant mass 
around the $Z$ peak and forward rapidity, and 
we show  the  result obtained 
with the values of scaling parameter  $r=1$ and 
TMD Gaussian width 
$q_s = 0.5$ GeV~\cite{BermudezMartinez:2018fsv,BermudezMartinez:2019anj}    
 and the result obtained by reducing the 
scaling parameter to $r = 0.75$ and 
increasing the Gaussian width to $q_s = 1.4$ 
GeV. Differences of order 10\% are observed at low $p_T$, 
affecting the $p_T$ shape significantly.  
For comparison the LHCb measurements~\cite{LHCb:2021huf} are 
also shown. 
We see that the $r=1$,  $q_s = 0.5$ GeV 
prediction is characterized by 
a bump in the theory/data ratio plot  
in the region of 
transverse momenta 
around the matching scale $\mu_m$, similarly to 
several other Monte Carlo results in the 
literature~\cite{ATLAS:2015iiu,CMS:2022ubq}.  
On the other hand, for the  
$r=0.75$,  $q_s = 1.4$ GeV 
prediction we see that  the bump 
in the intermediate $p_T$ region near the 
matching scale 
is much reduced,  and the shape in the 
theory/data ratio plot  is much flatter.

   For each choice of $(\mu_m , \mu_k)$, one can perform fits to 
  experimental data, and extract non-perturbative  TMD distributions;   
  by examining how the variation of the matching scales 
  influences the extracted distributions, one can then assess the  
  importance of power-suppressed terms beyond the leading power.

\section{Non-perturbative TMD parameter extraction}

Having verified the influence of the 
 matching scale parameter $r$ on 
the $p_T$  shape, 
we next investigate the impact of $r$ on the 
extraction of the non-perturbative TMD parameter 
$q_s$ from fits to data.

\begin{figure}
    \centering
    \includegraphics[width=0.55\linewidth]{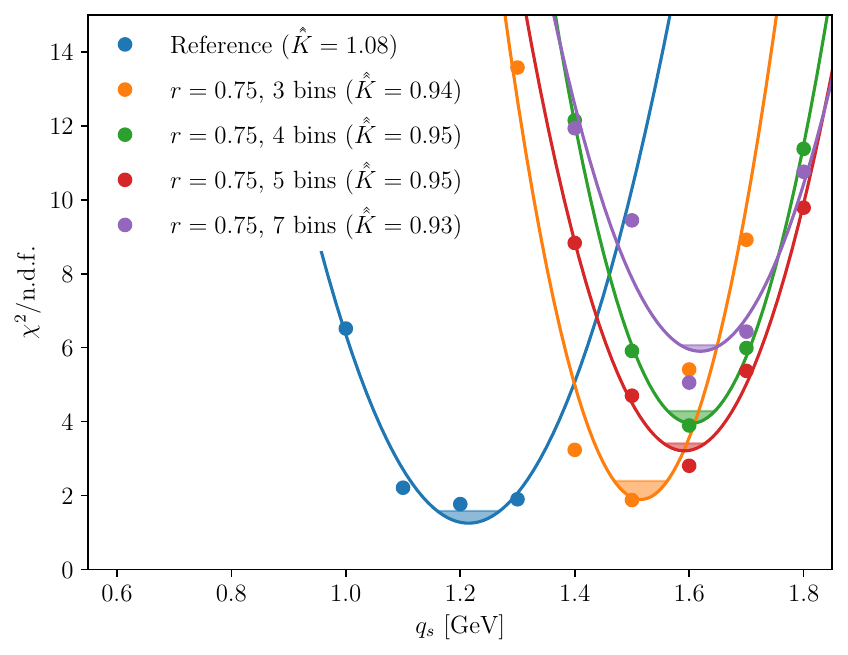}
    \caption{
        The $\chi^2/\rm{n.d.f.}$  versus $q_s$ obtained 
        from  fits  to LHCb data~\protect\cite{LHCb:2021huf} 
        by setting the matching scale ratio to $r=0.75$, for different 
        number of $p_T$ bins, compared
        to $r=1$ with four bins (``Reference'')~\protect\cite{Favart:2026vcn}.      
   }
    \label{fig:mat-fig2}
\end{figure}

The analysis framework is given in Ref.~\cite{Favart:2026vcn}. 
The predictions described in the previous section are compared with 
the experimental measurements~\cite{LHCb:2021huf}, 
 the $\chi^2$ per number of degrees of freedom (n.d.f.) is computed, 
and $q_s$ is extracted from the lowest    $\chi^2/\rm{n.d.f.}$  fit. 
It is demonstrated in Ref.~\cite{Favart:2026vcn} 
that, in order to fully exploit the constraining 
power of data, it is essential that correlated uncertainties across 
transverse momentum bins are taken into account, including full 
covariance matrices. Also, since 
the main sensitivity to $q_s$ comes from 
the shape of the $Z$-boson  $p_T$ distribution at low  $p_T$, 
 the overall normalization is set by a suitable normalization procedure, 
 which employs a  statistically-motivated ``profiling'' method
  for the normalization parameter , or $K$-factor.  
  This ``profiling'' method implies that the 
   $K$-factor already takes into account the full uncertainty model.

In Fig.~\ref{fig:mat-fig2}~\cite{Favart:2026vcn}  we show the result  from the 
analysis with $r=1$ (curve labelled ``Reference''), 
and results with  $r = 0.75$, using data in  different ranges in $p_T$ (where 
the number of bins refers to the data set~\cite{LHCb:2021huf}).

We note that the change in the best-fit $q_s$ value due to the modified matching scale 
parameter is significant and that, due to the 
flatter $p_T$  shape 
noted in  Fig.~\ref{fig:mat-fig1},   
the result 
is stable with respect to the number of bins, i.e., 
hardly any change is observed when 
including 4, 5 or 7 bins. 

We regard  the results 
in Figs.~\ref{fig:mat-fig1} and~\ref{fig:mat-fig2} as a 
preliminary indication  
 that the power corrections to the 
low-$p_T$ factorization, taken into account by the perturbative 
matching of TMD evolution in terms of the matching scales 
 $\mu_m$ and $\mu_k$, 
 can affect the extraction of TMD distributions significantly. 
 They can  improve the description of the 
shape of the vector-boson spectra in the low to moderate 
 $p_T$ region,   and 
influence the determination of non-perturbative TMD parameters. 
Further studies of power corrections and TMD 
matching are thus  relevant to enhance the 
quality of future TMD determinations.

\section{Conclusion}

We have presented a discussion of the effects 
of perturbative matching on the low-$p_T$ region in 
$Z$-boson production. 

We have analyzed  measurements in the forward rapidity region. 
This region probes small-$x$ QCD dynamics~\cite{Hautmann:2012sh}. 
The results presented may impact  
TMD applications to small-$x$ physics in 
lepton-proton and lepton-nucleus 
collisions~\cite{Proceedings:2020eah,LHeC:2020van}, 
including jets~\cite{Hautmann:2007yok}. 

As the forward region is dominated by 
valence-sea  quark interaction, it may 
be sensitive to 
the flavor dependence of TMD effects~\cite{Bury:2022czx}. 
We regard future studies of the matching 
in both the forward and central rapidity region 
as critically important to advance the quality of TMD determinations. 

Besides TMD distributions, the perturbative matching 
in the PB TMD method influences the evaluation of 
the rapidity evolution kernel~\cite{Martinez:2024mou,Martinez:2024twn}. 
It will thus also be relevant to further accurate investigations of 
the kernel's short-distance and long-distance contributions.

\section*{Acknowledgements}
We acknowledge useful discussions with 
B.~Bilin and H.~Jung. 
LF is supported by the ``Fonds de la Recherche 
Scientifique - FNRS''. 
AL acknowledges funding by 
Research Foundation - Flanders (FWO) (1278325N). 
LM acknowledges support by the DFG 
under Germany's Excellence Strategy 
390833306 - EXC 2121: Quantum Universe.

\bibliographystyle{QCDEX2026}
\bibliography{mat-qcdex2026_bibl}

\end{document}